\documentclass[11pt]{article}
\usepackage[round,authoryear]{natbib}
\PassOptionsToPackage{no-math}{fontspec}
\usepackage[UTF8,scheme=plain,fontset=fandol]{ctex}
\usepackage{metacircle}
\usepackage{float}
\paperdate{December 16, 2026}
\title{TriDO: Learning Neural Deformable\\Optimizers in Seconds}
\author{Bangzhe Huang\textsuperscript{1,3}\qquad Ziming Liu\textsuperscript{1,2,\textasteriskcentered}}
\affiliations{\textsuperscript{1}MetaCircle AI \quad
  \textsuperscript{2}College of AI, Tsinghua University \quad
  \textsuperscript{3}Department of Physics, Fudan University}
\correspondence{\textsuperscript{\textasteriskcentered}\,Corresponding author: Ziming Liu
  (\href{mailto:zmliu@tsinghua.edu.cn}{zmliu@tsinghua.edu.cn})}

\newcommand{\lead}[1]{\par\smallskip\noindent\textbf{#1.}\enspace}
\newcommand{\LN}{\operatorname{LN}}
\hypersetup{pdftitle={TriDO: Learning Neural Deformable Optimizers in Seconds},
  pdfauthor={Bangzhe Huang and Ziming Liu},bookmarksnumbered=true}
\begin{document}
\maketitle
\begingroup
\setlength{\intextsep}{0pt}
\begin{figure}[H]
\centering
\includegraphics[trim=0 0 0 150bp,clip,width=\linewidth]{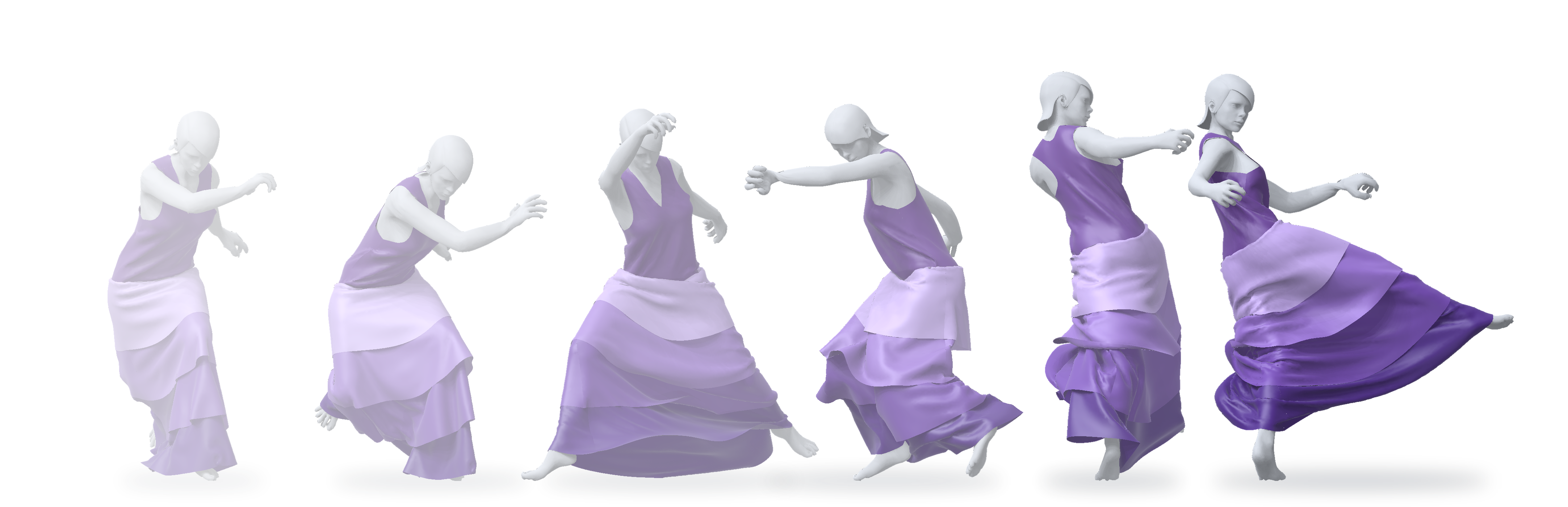}
\caption{\textbf{Cloth simulation after 32.12 seconds of training.}
TriDO on NeDO's Kick sequence after 5,000 steps from scratch on one NVIDIA A100. Timing covers only the training loop.}
\label{fig:kick}
\end{figure}
\endgroup
\begingroup
\linespread{1.01}\selectfont
\enlargethispage{24pt}
\begin{metaabstract}
Simulating deformable objects remains computationally demanding, particularly when realistic motion must be achieved within a limited number of solver iterations. Neural Deformable Optimizer (NeDO) has shown that a remarkably small neural network can learn to solve these problems. Yet a simple question remains: how much can we gain by making better use of the optimization history already available to the solver? We introduce the Tri-View Deformable Optimizer (TriDO), which represents the current gradient, past gradients, and past updates as three distinct tokens. Through cross-view attention, each vertex learns to interpret its own optimization history before exchanging information with its neighbors. Despite having fewer parameters than NeDO, TriDO reduces mean trajectory RMSE by 36.1\% across 14 simulation scenes under the same training budget. We further explore how quickly a competitive neural deformable optimizer can be trained in practice. By combining TriDO with a dedicated training schedule and an optimized implementation, we achieve competitive simulation accuracy in just 5,000 training steps, with the entire training loop taking only 32 seconds on a single NVIDIA A100.
Code and the 5k checkpoint are available at \mbox{\url{https://github.com/MetaCircleAI/TriDO}}.
\end{metaabstract}
\endgroup

\section{Introduction}
The motion of a garment may appear effortless, yet reproducing it numerically is anything but simple. Even a single fold can involve a delicate interplay between elasticity, inertia, friction, and contact. Implicit time integration offers an effective way to simulate such complex dynamics, particularly for stiff materials and large time steps~\citep{cloth}. This comes at a computational cost, however: at every time step, the simulator must solve a nonlinear optimization problem involving potentially hundreds of thousands of degrees of freedom. How much progress a solver can make in just a few iterations is therefore central to the practical efficiency of deformable simulation.

\clearpage
\noindent A particularly elegant approach to this problem is to learn the optimizer itself~\citep{learning}. Rather than asking a neural network to predict how a garment will move~\citep{mesh}, Neural Deformable Optimizer (NeDO)~\citep{nedo} asks it to learn how to minimize the underlying physical energy. This seemingly subtle distinction allows the simulator to retain its physical formulation while benefiting from a learned update rule. Remarkably, with little more than a hundred thousand parameters and entirely self-supervised training, NeDO demonstrates that a lightweight neural network can serve as an effective optimizer across a wide range of deformable simulations.

What makes a good optimizer? The negative gradient gives us a direction of descent, but says little about how far we should travel. Much of the information needed to make that decision lies in the history of the optimization itself. How did the gradient change in response to the previous update? Did a large displacement barely affect it, or was a small step enough to reverse its direction? Indeed, classical quasi-Newton methods have long exploited such relationships to infer local curvature~\citep{lbfgs}. Interestingly, much of this information is already available to NeDO, where the current gradient, past gradients, and past updates are concatenated and passed through a single multilayer perceptron (MLP). This observation raises a natural question: could a more structured representation of the same information lead to a better optimizer?

\begin{figure}[H]
\centering
\includegraphics[width=.96\linewidth]{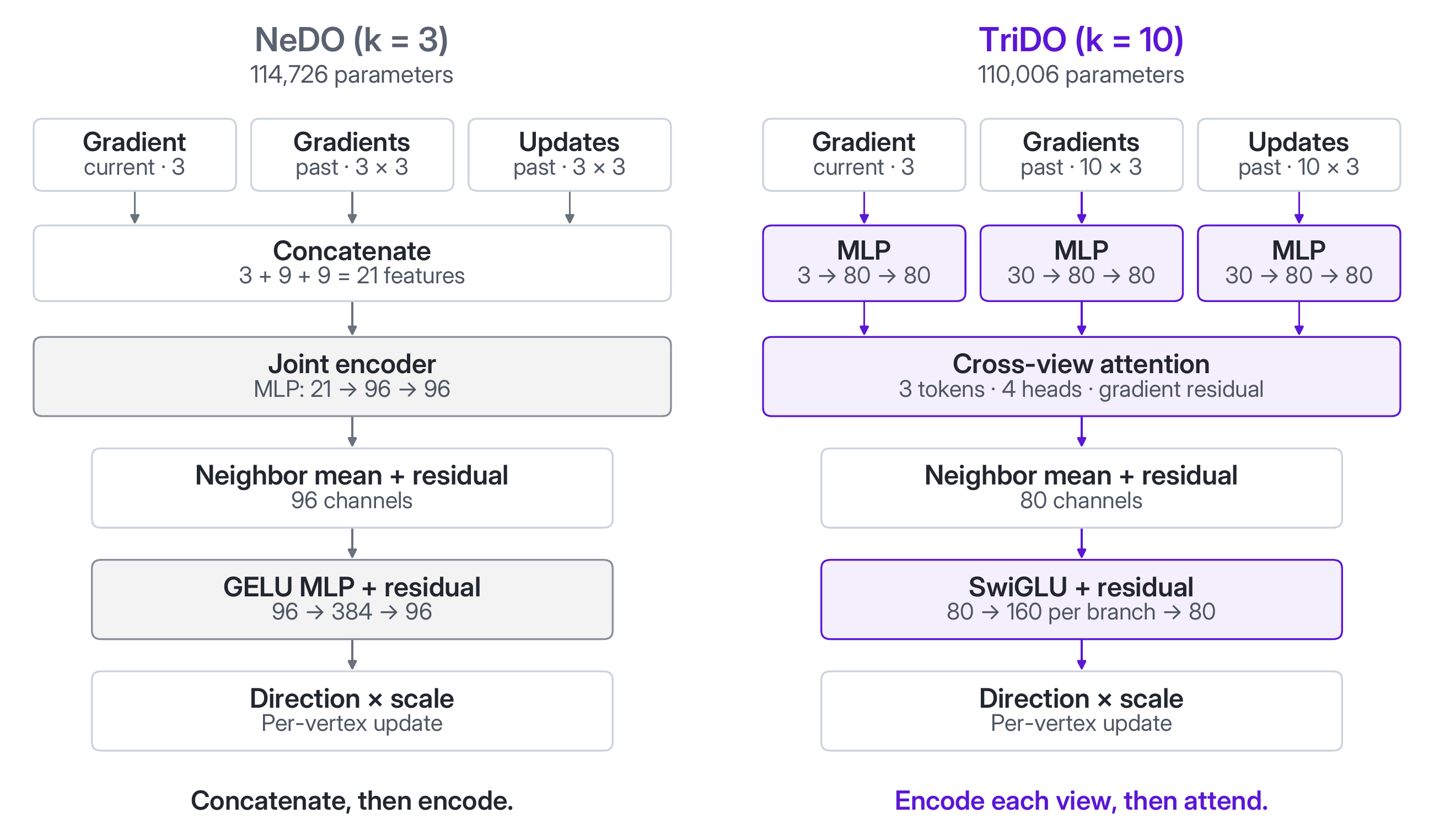}
\caption{\textbf{Two ways to represent solver history.} NeDO encodes one concatenated vector. TriDO attends over three signal types at each vertex before passing a single feature vector to its neighbors. We show the main configurations; the matched-history comparison uses $k=3$ for both.}\label{fig:architecture}
\end{figure}

We explore this question through the \emph{Tri-View Deformable Optimizer} (TriDO). Our design follows a simple intuition: before a vertex exchanges information with its neighbors, it should first make sense of its own optimization history. To this end, we represent the current gradient, past gradients, and past updates as three distinct tokens and allow them to interact through attention (Fig.~\ref{fig:architecture}). An appealing property of this design is that the number of tokens remains constant regardless of how much history we retain. A longer history therefore adds parameters only to the input projections, without increasing the cost of attention or spatial message passing.

\begin{figure}[H]
\centering
\includegraphics[width=.94\linewidth]{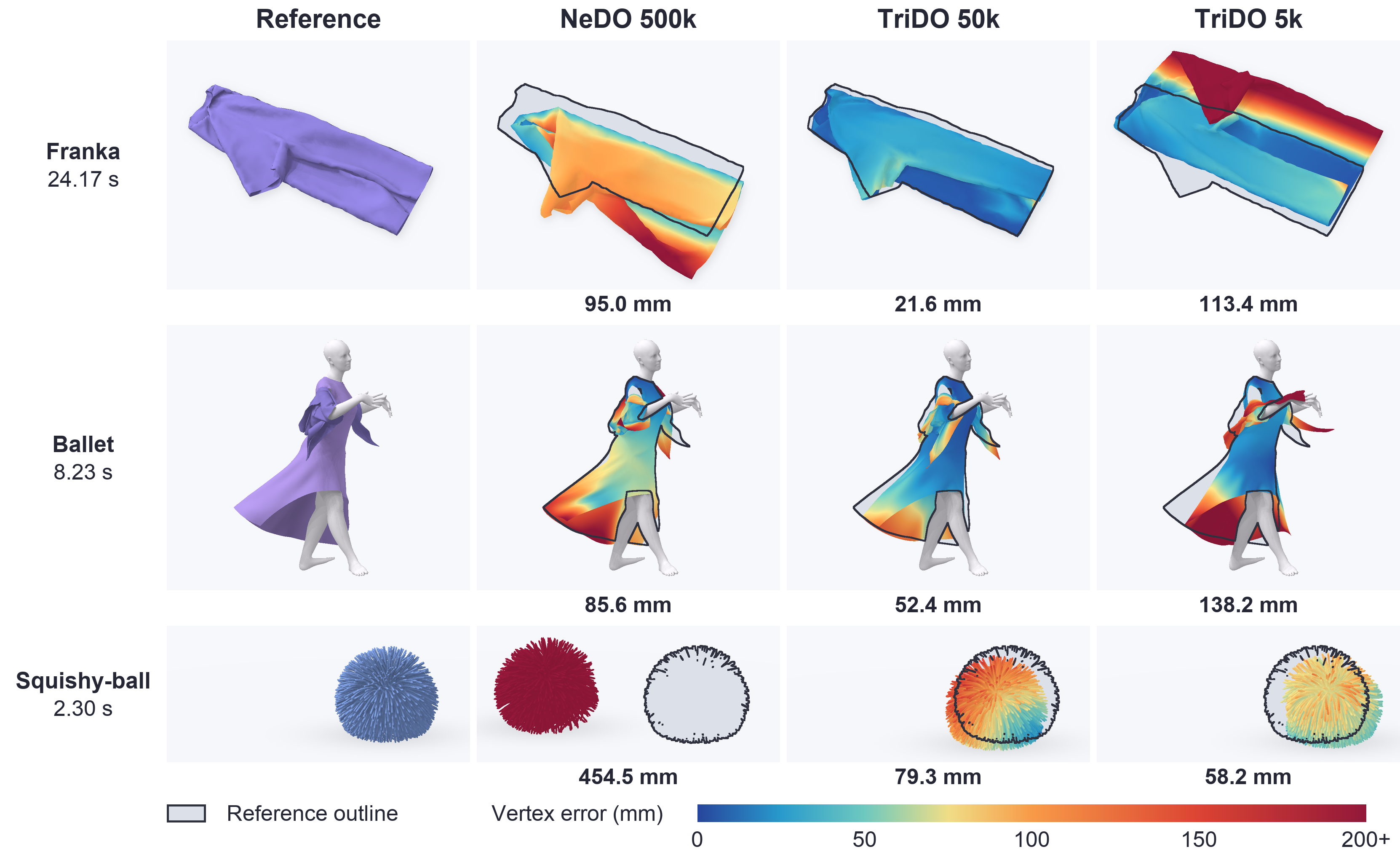}
\caption{\textbf{Where does the simulation depart from the reference?} Each row shows the same instant from the same viewpoint. The first column shows the numerical reference; the others show vertex errors on the predicted surfaces, with the reference outline overlaid. Numbers below each prediction give single-frame RMSE. On Squishy-ball, NeDO reproduces the ball's shape reasonably well, but the ball drifts sideways after impact, accounting for most of the error. NeDO uses $k=3$ and TriDO uses $k=10$.}
\label{fig:vertexbudget}
\end{figure}

\clearpage
\noindent Ultimately, what matters in a deformable simulation is the motion it produces. We therefore compare entire simulated trajectories against independently computed numerical references. Figure~\ref{fig:vertexbudget} shows how the simulations differ, from the folds of a dancer's skirt to where a soft ball settles after bouncing. Given exactly the same information as NeDO, TriDO reduces mean trajectory RMSE by 33.4\% across 14 scenes. Extending its history from three to ten iterations brings this improvement to 36.1\%, under the same training budget. We also find that the order in which information is combined matters: allowing vertices to interpret their optimization histories before spatial aggregation yields more accurate trajectories on 13 of 14 scenes than reversing this order, with exactly the same number of parameters.

A second, more practical question is how quickly we can train a competitive neural deformable optimizer. The TriDO model behind the 36.1\% error reduction took less than five minutes to train on a single NVIDIA A100. How much further could we go? By combining TriDO with a dedicated short training schedule and an optimized implementation, we learned to produce the garment motion in Fig.~\ref{fig:kick} in just 32 seconds. This required only 5,000 training steps, one hundredth of the 500,000 steps in the original NeDO protocol~\citep{nedo}.

\section{Related Work}
\lead{Implicit simulation of deformable objects} Since the seminal work of Baraff and Witkin~\citep{cloth}, implicit integration has become a standard tool for simulating stiff deformable objects. Its practical appeal lies in the ability to take large time steps, although much of the computational burden is transferred to the nonlinear solver. This makes the design of efficient solvers particularly important. NeDO~\citep{nedo} offers an interesting perspective on this long-standing problem by learning the iterative update rule while retaining the underlying physical model. Our work builds directly on this formulation and focuses on the architecture of the learned optimizer.

\lead{Learning to optimize} A common approach to learning an optimizer is to use a recurrent network to learn both how to update parameters and what to remember from previous iterations~\citep{learning}. NeDO~\citep{nedo} takes a more explicit approach by maintaining a short history of gradients and updates. We find this formulation particularly interesting because it separates two closely related questions: what information should an optimizer retain, and how should it use that information? TriDO focuses on the latter, exploring how different components of the optimization history can be represented and combined.

\lead{Graph neural networks for physical simulation} Graph neural networks provide a natural representation for physical systems discretized over meshes. By exchanging messages between neighboring vertices, they can capture local interactions and learn complex dynamics~\citep{mesh}. In learned optimizers such as NeDO, message passing serves a somewhat different purpose: it helps determine how neighboring vertices should move together during optimization. TriDO introduces an additional form of interaction through attention~\citep{attention}. Rather than attending over vertices, we attend over the different sources of optimization information available at each vertex, leaving spatial communication to the mesh graph.

\section{Method}
\begingroup
\setlength{\abovedisplayskip}{6pt}
\setlength{\belowdisplayskip}{6pt}
\subsection{Problem Formulation}
Following NeDO~\citep{nedo}, we formulate each implicit time step of a deformable simulation as a minimization problem:
\begin{equation}
 x^*=\arg\min_{x\in\mathcal X}\Phi(x),
\end{equation}
where $x\in\mathbb R^{N\times3}$ denotes the positions of $N$ vertices, $\mathcal X$ the feasible set, and $\Phi$ the incremental potential incorporating inertia, elasticity, and contact.

At solver iteration $t$, the optimizer receives the current gradient $g_t=\nabla\Phi(x_t)$, together with the gradients and updates from the previous $k$ iterations:
\begin{equation}
 G_t=[g_{t-1},\ldots,g_{t-k}],\quad U_t=[u_{t-1},\ldots,u_{t-k}].
\end{equation}
Given the mesh connectivity $\mathcal G$ and the previous step scale $s_{t-1}$, it predicts an update and a new step scale:
\begin{equation}
 (u_t,s_t)=\mathcal F_\theta(g_t,G_t,U_t,\mathcal G,s_{t-1}).
\end{equation}
TriDO operates within exactly this formulation. The difference lies in how $\mathcal F_\theta$ processes the information it receives.

\subsection{Tri-View Deformable Optimizer}
\lead{Three views of optimization history} At each vertex, we represent the current gradient, past gradients, and past updates as three distinct tokens. Three independent two-layer MLPs with SiLU activations project the corresponding inputs into a common latent space of dimension $d=80$:
\begin{equation}
 Z_i=\begin{bmatrix}
 E_c(\widetilde g_{t,i})\\
 E_g(\widetilde G_{t,i})\\
 E_u(\widetilde U_{t,i})
 \end{bmatrix}\in\mathbb R^{3\times d}.
\end{equation}
Tildes denote preprocessed inputs. We normalize gradients by the current root-mean-square gradient on free coordinates and stored updates by the current per-axis scale.

Each token represents a type of information rather than a particular point in time. Extending the history from three to ten iterations therefore introduces only 3,360 additional parameters, leaving the rest of the architecture unchanged.

\lead{Cross-view attention} A gradient that has remained consistent over several iterations may call for a different response from one that has repeatedly changed direction. We let the three views interact through multi-head self-attention~\citep{attention}. Each of the four heads projects the layer-normalized tokens into queries, keys, and values $Q,K,V\in\mathbb R^{3\times20}$ and computes
\begin{equation}
\begin{aligned}
 A&=\operatorname{softmax}_{\rm row}(QK^\top/\sqrt{20}),\\
 \alpha_b&=\tfrac13\sum_{a=1}^3 A_{ab},\qquad
 m=\sum_{b=1}^3\alpha_b V_b .
\end{aligned}
\end{equation}
Averaging the attention weights \emph{after} softmax yields a single output per head. We concatenate the four outputs and retain a direct path from the current gradient:
\begin{equation}
 h_i=E_c(\widetilde g_{t,i})+W_o[m_i^1;\ldots;m_i^4].
\end{equation}

\lead{Spatial aggregation and update prediction} Having interpreted its own optimization history, each vertex now shares a single feature vector with its neighbors. We perform one round of message passing over the mesh:
\begin{equation}
 h'_i=h_i+W_n\frac{1}{|\mathcal N(i)|}\sum_{j\in\mathcal N(i)}\LN(h_j),
\end{equation}
where $\mathcal N(i)$ denotes the one-ring neighborhood of vertex $i$.

We further refine these features with a residual SwiGLU block~\citep{glu} of hidden width $2d$. Following NeDO, we predict a direction $d_{t,i}\in[-1,1]^3$ for each vertex and a positive per-axis step scale $s_t$ shared across the mesh. The resulting update is $u_{t,i}=s_t\odot d_{t,i}$.

\endgroup
\section{Experimental Setup}
\lead{Training} We train both optimizers from scratch on the garment simulation tasks released with NeDO~\citep{nedo}, using the same physical model and self-supervised objective. Our main comparison uses a common training schedule of 50,000 steps. Unless otherwise noted, TriDO retains ten past solver iterations and NeDO retains three. We use a single training seed and one NVIDIA A100 per run.

\lead{Evaluation} To evaluate how accurately the learned optimizers reproduce the motion of deformable objects, we independently compute numerical reference trajectories for 14 of the 15 scenes released with NeDO. We use a Newton solver for elastic solids and projected L-BFGS for scenes involving contact, allowing substantially more iterations than the learned optimizers. The reference trajectories are used only for evaluation, never as training targets.

We measure the root mean squared error (RMSE) between simulated and reference vertex positions over the entire trajectory, without spatial alignment. We report the arithmetic mean across scenes, giving each scene equal weight regardless of its duration or mesh resolution. Both learned optimizers use the original iteration budget of each scene.

\clearpage
\section{Results}
\begingroup
\setlength{\intextsep}{5pt}
\begin{table}[H]
\centering
\caption{\textbf{Simulation accuracy across 14 scenes.} Wins and losses compare trajectory RMSE against NeDO ($k=3$) at 50k and 500k on completed scenes. Parentheses give net wins. Means require all 14 scenes. Loop time excludes setup and final checkpointing; the resumed 500k run has no comparable timing.}
\label{tab:main}
\fontsize{10}{12}\selectfont
\setlength{\tabcolsep}{3pt}
\renewcommand{\arraystretch}{1.2}
\begin{tabular*}{\linewidth}{@{\extracolsep{\fill}}lrrrrcccr@{}}
\toprule
\multicolumn{5}{@{}l}{\color{MetaPurple}\bfseries Model and training} & & \multicolumn{2}{c}{\color{MetaPurple}\bfseries W--L vs.\ NeDO} & RMSE \\
\cmidrule(r){1-5}\cmidrule(lr){7-8}
Model & Steps & $k$ & Params & Loop (s) & Done & 50k & 500k & (mm)$\downarrow$ \\
\midrule
\multicolumn{9}{@{}l}{\color{MetaJiuliPurple}\bfseries A. History length} \\
NeDO & 50k & 1 & 113,574 & 463.65 & 14/14 & 6--8 ($-2$) & 8--6 ($+2$) & 89.11 \\
TriDO & 50k & 1 & 105,686 & 239.02 & 13/14 & 5--8 ($-3$) & 9--4 ($+5$) & -- \\
\addlinespace[2pt]
NeDO & 50k & 3 & 114,726 & 483.68 & 14/14 & -- & 8--6 ($+2$) & 66.89 \\
TriDO & 50k & 3 & 106,646 & 266.67 & 14/14 & 10--4 ($+6$) & 11--3 ($+8$) & 44.52 \\
\addlinespace[2pt]
NeDO & 50k & 10 & 118,758 & 509.13 & 14/14 & 7--7 ($0$) & 8--6 ($+2$) & 4,596.38 \\
\textbf{TriDO} & 50k & 10 & 110,006 & 269.27 & 14/14 & 10--4 ($+6$) & 11--3 ($+8$) & \mcBest{42.77} \\
\addlinespace[2pt]
NeDO & 50k & 20 & 124,518 & 462.71 & 13/14 & 8--5 ($+3$) & 8--5 ($+3$) & -- \\
TriDO & 50k & 20 & 114,806 & 251.61 & 14/14 & 7--7 ($0$) & 10--4 ($+6$) & 66.55 \\
\midrule
\multicolumn{9}{@{}l}{\color{MetaJiuliPurple}\bfseries B. Training budget} \\
NeDO & 500k & 3 & 114,726 & -- & 14/14 & 6--8 ($-2$) & -- & 93.09 \\
\addlinespace[2pt]
NeDO & 5k & 3 & 114,726 & 67.17 & 12/14 & 4--8 ($-4$) & 3--9 ($-6$) & -- \\
NeDO & 5k & 10 & 118,758 & 70.70 & 14/14 & 7--7 ($0$) & 9--5 ($+4$) & 3,030.81 \\
\addlinespace[2pt]
TriDO & 5k & 3 & 106,646 & 31.38 & 14/14 & 6--8 ($-2$) & 7--7 ($0$) & 76.52 \\
\textbf{TriDO} & 5k & 10 & 110,006 & 32.12 & 14/14 & 6--8 ($-2$) & 9--5 ($+4$) & \mcBest{61.18} \\
\midrule
\multicolumn{9}{@{}l}{\color{MetaJiuliPurple}\bfseries C. TriDO ablations} \\
Joint encoding & 50k & 10 & 109,846 & 254.50 & 14/14 & 10--4 ($+6$) & 11--3 ($+8$) & 49.99 \\
Mean fusion & 50k & 10 & 90,566 & 280.72 & 14/14 & 8--6 ($+2$) & 11--3 ($+8$) & 48.49 \\
Plain FFN & 50k & 10 & 109,926 & 288.12 & 14/14 & 9--5 ($+4$) & 11--3 ($+8$) & 51.13 \\
Spatial first & 50k & 10 & 110,006 & 285.42 & 14/14 & 7--7 ($0$) & 11--3 ($+8$) & 59.08 \\
No spatial agg. & 50k & 10 & 103,366 & 249.91 & 14/14 & 3--11 ($-8$) & 5--9 ($-4$) & 6,200.12 \\
\bottomrule
\end{tabular*}
\end{table}
\endgroup

\subsection{Simulation Accuracy}
How much can we gain from the history already available to NeDO? We train both optimizers for 50,000 steps with three past iterations ($k=3$). TriDO reduces mean trajectory RMSE by 33.4\%, from 66.89 to 44.52\,mm (Table~\ref{tab:main}A). It achieves lower error on ten of the fourteen scenes despite using 7.0\% fewer parameters.

Extending TriDO's history to ten iterations brings the mean error down to 42.77\,mm, a 36.1\% reduction relative to NeDO at $k=3$ (Table~\ref{tab:main}A). Most of this gain is already present with just three past iterations. With ten past iterations, NeDO exhibits severe drift on Basketball. Even over the remaining thirteen scenes, its mean error rises slightly, from 67.18 to 69.56\,mm. At $k=20$, NeDO stops early on Basketball and TriDO's mean error rises to 66.55\,mm.

\clearpage
\begingroup
\linespread{1.01}\selectfont
\setlength{\intextsep}{6pt}
\subsection{Learning an Optimizer in Seconds}
Our experiments so far have focused on the optimizer architecture itself. We now turn to a more practical question: how quickly can we train a competitive neural deformable optimizer?

To explore this question, we combine TriDO with a dedicated short training schedule and an optimized implementation. We train both optimizers from scratch at a range of training budgets (Fig.~\ref{fig:trainingbudget}). For the shortest schedule, we adjust the learning rates, contact ramp, and rollout horizons to fit 5,000 steps. We further accelerate training through fused GPU kernels and CUDA graphs.

\begin{figure}[H]
\centering
\includegraphics[width=\textwidth]{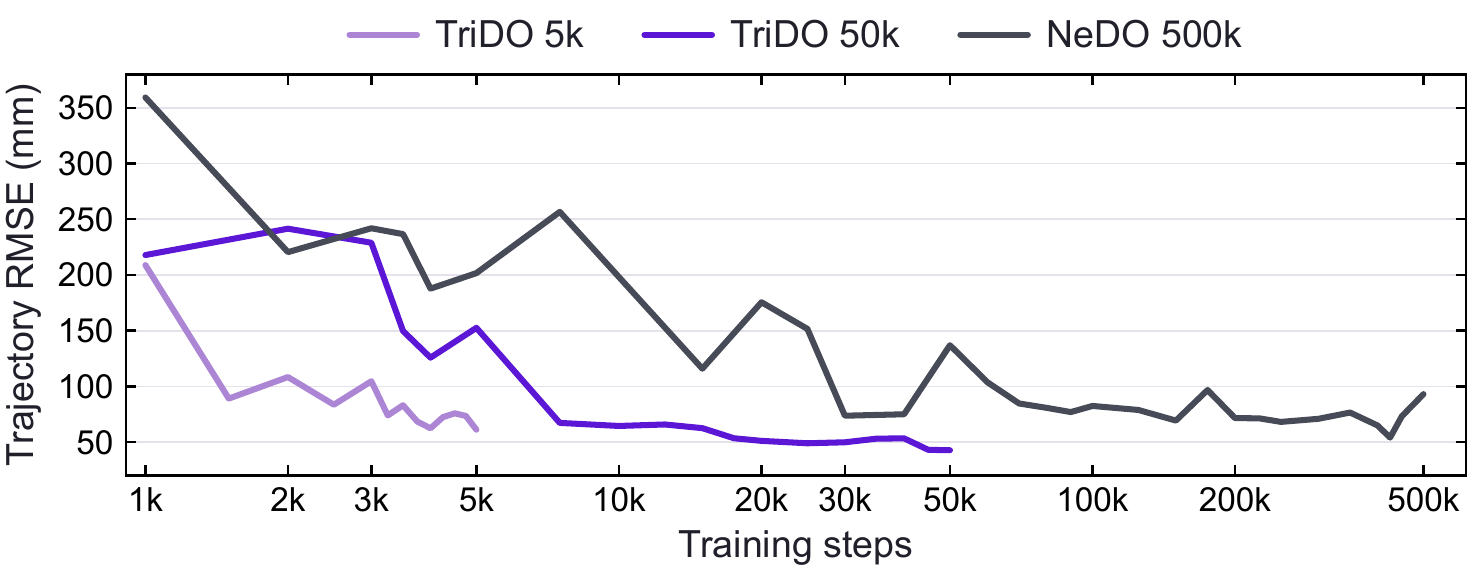}
\caption{\textbf{How many training steps does a learned optimizer need?} Each curve connects independent runs of one training schedule, with the learning rates annealed to their final values at each budget. For this exploratory comparison, we exclude failed simulations and scenes with trajectory RMSE above 1\,m. The mean therefore covers 2--14 scenes per run. All three endpoints include all 14 scenes.}
\label{fig:trainingbudget}
\end{figure}

The 50k TriDO model took 269.27 seconds to train on a single NVIDIA A100. Perhaps more surprisingly, the 5k model was already competitive with our reproduction of NeDO trained for 500,000 steps~\citep{nedo}, with the entire training loop taking just 32.12 seconds. With one hundredth as many training steps, TriDO achieved lower trajectory error on nine of fourteen scenes (Table~\ref{tab:main}B). The difference in mean RMSE (61.18 vs.\ 93.09\,mm) owes much to a single scene, Squishy-ball, where NeDO drifts sideways after impact (Fig.~\ref{fig:vertexbudget}). Excluding this scene narrows the gap, but TriDO still achieves a lower mean RMSE over the remaining thirteen scenes (61.78 vs.\ 69.25\,mm).

\subsection{Why Does TriDO Work?}
If TriDO makes better use of past iterations, how much of its advantage would remain without them? We gave both optimizers the same physical state and optimization history and asked each to advance the simulation by one time step.

\begin{finding}[Paired comparison]
After five solver iterations, TriDO was closer to the numerical reference in 215 of 250 cases, with a \textbf{28.5\%} lower mean positional RMSE. When we cleared the past gradients and updates just once at the start of each solve, keeping the step scale intact, this advantage shrank to \textbf{6.0\%}.
\end{finding}

We were curious whether it also mattered \emph{when} a vertex shared its history with its neighbors. We reversed the order of the two operations in TriDO, aggregating each of the three tokens over neighbors before combining them at each vertex. This simple change left the parameter count unchanged, yet raised mean trajectory RMSE from 42.77 to 59.08\,mm. Combining the tokens first gave lower error on thirteen of fourteen scenes (Table~\ref{tab:main}C).

\clearpage
\subsection{Inference-Time Efficiency}
\noindent\begin{minipage}[c]{.53\linewidth}
How many solver iterations can TriDO save at a given accuracy? After 50,000 training steps, TriDO matched NeDO's accuracy with half as many iterations per time step (Fig.~\ref{fig:budget}). Across all fourteen scenes, mean trajectory RMSE was 42.77\,mm for TriDO at the original budget and 43.39\,mm for NeDO at twice that budget.
\end{minipage}\hfill
\begin{minipage}[c]{.44\linewidth}
\includegraphics[width=\linewidth]{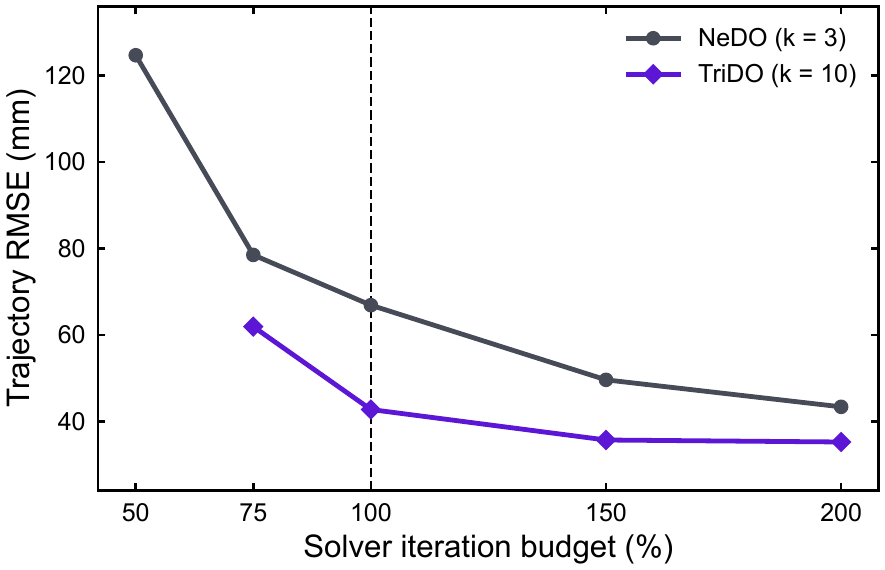}
\end{minipage}
\par\begingroup
\captionsetup{hypcap=false}
\captionof{figure}{\textbf{Accuracy versus solver iterations.} The dashed line marks the original budget. We report means over all 14 scenes, omitting TriDO at 50\% because only 13 scenes finish.}
\label{fig:budget}
\endgroup

\section{Discussion and Conclusion}
How much can we gain from information that is already available? Most of TriDO's improvement over NeDO is already present when both optimizers see the same three past iterations. In our paired experiment, clearing past gradients and updates at the start of the solve narrows TriDO's advantage from 28.5\% to 6.0\% after five iterations. Together with the spatial-first ablation, these results support a simple design principle: let each vertex interpret its own history before exchanging information with its neighbors.

Beyond simulation accuracy, our results suggest that learning a deformable optimizer need not be a lengthy process. By combining architectural improvements with a tailored training schedule and an efficient implementation, we trained a competitive optimizer in just 32 seconds on a single NVIDIA A100. Extending the training budget to 50,000 steps further reduced mean trajectory RMSE from 61.18 to 42.77\,mm, with less than five minutes of training.

When training takes only seconds, do we need a single optimizer for every problem? We might instead train an optimizer for the simulation at hand, much as we configure a numerical solver for a particular physical system.

\lead{Limitations and future directions} A longer history did not consistently improve accuracy. TriDO retains a fixed number of iterations, yet the relevance of an update may change abruptly when a new contact alters the local energy landscape. Could an optimizer learn not only how to interpret its history, but also what to remember and when to forget?

We use a fixed iteration budget per scene. Yet a ball may need fewer iterations in free fall than at impact. Could TriDO use its optimization history to decide when to stop?
\par\endgroup

\begingroup
\setlength{\bibsep}{2.5pt}
\renewcommand{\bibfont}{\linespread{1}\footnotesize}
\bibliographystyle{plainnat}
\bibliography{references}
\endgroup
\end{document}